\documentclass[longauth]{aa}

\usepackage{graphicx}
\usepackage{txfonts}
\usepackage{subcaption}         
\usepackage{lscape}             
\usepackage{placeins}           

\usepackage{natbib,twoopt}
\usepackage{amsmath}
\usepackage{amssymb}
\usepackage{gensymb}
\usepackage[separate-uncertainty=true]{siunitx}

\usepackage[colorlinks = true,
            linkcolor = blue,
            urlcolor  = blue,
            citecolor = blue,
            anchorcolor = blue]{hyperref}
\usepackage{hyperref}

\usepackage{xcolor}

\begin{document}

\title{MAGIC observations of GRB 190829A and GRB 201015A:
Two long GRBs with low isotropic‑equivalent prompt gamma‑ray energies}
%

\author{
\fontsize{8.45}{8.45}\selectfont
K.~Abe\inst{1} \and
J.~Abhir\inst{2} \and
A.~Abhishek\inst{3} \and
V.~A.~Acciari\inst{4} \and
A.~Aguasca-Cabot\inst{5} \and
I.~Agudo\inst{6} \and
I.~Albanese\inst{7} \and
T.~Aniello\inst{8} \and
L.~A.~Antonelli\inst{8} \and
A.~Arbet Engels\inst{9}
% ...
}
\institute { Japanese MAGIC Group: Department of Physics, Tokai University, Hiratsuka, 259-1292 Kanagawa, Japan
\and ETH Z\"urich, CH-8093 Z\"urich, Switzerland
\and Universit\`a di Siena and INFN Pisa, I-53100 Siena, Italy
\and Institut de F\'isica d'Altes Energies (IFAE), The Barcelona Institute of Science and Technology (BIST), E-08193 Bellaterra (Barcelona), Spain
\and Universitat de Barcelona, ICCUB, IEEC-UB, E-08028 Barcelona, Spain
\and Instituto de Astrof\'isica de Andaluc\'ia-CSIC, Glorieta de la Astronom\'ia s/n, 18008, Granada, Spain
\and Universit\`a di Padova and INFN, I-35131 Padova, Italy
\and National Institute for Astrophysics (INAF), I-00136 Rome, Italy
\and Max-Planck-Institut f\"ur Physik, D-85748 Garching, Germany
% ...
}

\date{Received xx, yy, 2026}

\abstract{
The discovery of very-high-energy (VHE, $E>100$\,GeV) gamma-ray emission from the bright long gamma-ray burst (GRB) GRB~190114C by the MAGIC telescopes opened a new era in GRB physics.
While most of VHE GRBs detected so far have high isotropic-equivalent prompt gamma-ray energies ($E_{\rm \gamma,iso}>10^{53}$\,erg), H.E.S.S. detected VHE photons from a long GRB~190829A ($z=0.0785 \pm 0.0005$), which has a lower isotropic-equivalent prompt gamma-ray energy of $E_{\rm \gamma,iso}\sim2\times10^{50}$\,erg.
Some models suggest that GRB~190829A has a narrow jet.
To deepen our understanding of the VHE emission mechanism in GRBs with low isotropic-equivalent prompt gamma-ray energies, a larger sample of VHE GRBs is required.
With this motivation, we report MAGIC observations of two such GRBs, GRB~190829A and GRB~201015A.
The first one is GRB~190829A, which was observed on the second night after the trigger.
A detailed analysis of the MAGIC data revealed a gamma-ray excess above $\sim200$\,GeV with a significance of about $3\sigma$.
The derived upper limit on the energy flux of GRB~190829A is consistent with the light curve measured by H.E.S.S.
The second GRB is GRB~201015A, which has an isotropic-equivalent prompt gamma-ray energy smaller by a factor of two than that of GRB~190829A ($E_{\rm \gamma,iso}\sim1\times10^{50}$\,erg), while having a higher redshift of 0.426.
The MAGIC observation of this GRB started only \SI{33}{\second} after the burst trigger.
Evidence of a gamma-ray signal is found above $\sim140$\,GeV at a significance of $\sim3\sigma$.
With the assumption that the observed VHE gamma-ray events correspond to GRB~201015A, we applied a numerical model of GRB afterglow to a multiwavelength data set.
The obtained model of GRB~201015A explains early X-ray, optical and radio data, and suggests the existence of a narrow jet reproducing the achromatic optical peak observed at an early epoch.
On the other hand, the model has difficulty accounting for the putative VHE flux.
Alternative scenarios for the putative VHE flux are discussed.
}


\maketitle

\section{Introduction}
\label{sec:intro}
Gamma-ray bursts (GRBs) are intrinsically the most luminous explosions in the Universe \citep[e.g.][]{Piran2004,Zhang2018}.
They are thought to originate from the core collapse of massive stars or binary neutron star mergers \citep{Woosley1993,Eichler1989}.
The duration of the initial brief emission (prompt emission) in the former is generally longer than that in the latter.
A duration of 2 seconds is commonly used to distinguish long and short GRBs \citep{Kouveliotou1993}.
While the prompt emission typically lasts from less than a second to at most several minutes and shows a complex light curve with sub-second variability \citep[e.g.][]{Norris1996, Kumar2015,Peer2015}, the subsequent emission (afterglow) is detected for several days or longer and its flux, after an initial rise, smoothly decreases as a power-law (PL) in time \citep{Meszaros1997}.
Once space-borne telescopes detect the prompt emission from GRBs in X-ray and gamma-ray bands, several instruments initiate follow-up observations after receiving the alert from satellites, providing multiwavelength observations of the afterglow phase.

Afterglow radiation is thought to be produced when the ultra-relativistic jet interacts with the surrounding medium \citep{Meszaros1993}.
In most cases, multiwavelength afterglow observations from radio to GeV gamma-rays can be explained by electron synchrotron radiation from the forward shock \citep{Sari1998}, with a possible early time contribution from the reverse shock running into the jet \citep{Kobayashi2000}.
In 2019, the MAGIC telescopes discovered  very-high-energy (VHE, $E>100$\,GeV) gamma-ray emission from a long GRB~190114C in the afterglow phase \citep{grb190114c_discovery}.
This burst was very energetic (the isotropic-equivalent prompt gamma-ray energy $E_{\rm \gamma,iso}\sim3\times10^{53}$\,erg) and was also one of the closest GRBs ever observed by MAGIC ($z\sim0.42$).
The observational delay of the MAGIC telescopes was one of the shortest, being around 60 seconds.
Together with other multiwavelength data, the VHE gamma-ray emission from GRB~190114C is consistent with being synchrotron self-Compton (SSC) radiation, and is found to carry a power comparable to that of synchrotron component \citep{grb190114c_mwl}.
Moreover, the afterglow parameters inferred from the multiwavelength modelling are broadly consistent with those commonly found in GRB afterglows.
This result indicates that the detection of VHE gamma rays does not necessarily require unusual afterglow parameters and may therefore be achievable in other GRBs under favourable conditions.

Apart from GRB~190114C, several other detections of VHE gamma-ray emission from long GRBs have been reported by H.E.S.S. (GRB~180720B and GRB~190829A \citep{grb180720b, grb190829a}, MAGIC (GRB~201216C \citep{grb201216c}, and also the Large High Altitude Air Shower Observatory (GRB~221009A \citep{LHAASO2023}.
However, in order to understand and confirm how VHE gamma-ray emission is produced and whether there might be more than one production mechanism efficiently producing VHE gamma-ray emission, a larger sample of VHE GRBs is needed.
Despite the limited number of GRBs detected in the VHE regime, GRB~190829A is distinct from the others in terms of its isotropic-equivalent prompt gamma-ray energy release, which is about three orders of magnitude lower ($E_{\rm \gamma,iso}\sim2\times10^{50}$\,erg) than that of the other VHE GRBs.

Several interpretations for the nature of GRBs with low isotropic-equivalent prompt gamma-ray energies
($E_{\rm \gamma,iso}\sim10^{50}$\,erg) \citep[e.g.][]{Campana2006,Ghisellini2006}, 
have been proposed in the literature. 
These include ordinary long GRBs observed off-axis \citep[e.g.][]{Yamazaki2003,Ramirez-Ruiz2005,Pescalli2015,Aloy2018,Sato2021}, intrinsically less energetic GRBs \citep[e.g.][]{Amati2007}, and relativistic shock breakout scenarios \citep[e.g.][]{Waxman2007,Bromberg2011,Nakar2012}.
In some cases, such as GRB~190829A, a hybrid scenario combining shock breakout emission with a collimated relativistic outflow has also been suggested \citep{Chand2020}.

In order to better understand the properties of GRBs with low isotropic-equivalent prompt gamma-ray energies, we focus on two such bursts, GRB~190829A and GRB~201015A.
GRB~201015A is a long GRB with $E_{\rm \gamma,iso}\sim1\times10^{50}$\,erg, which is about half that of GRB~190829A.
We performed follow-up observations of these two GRBs with the MAGIC telescopes.
A dedicated analysis of the observational data shows hints of VHE gamma-ray emission from both GRBs during their afterglow phases.
This paper also reports interpretations of the multiwavelength data based on detailed numerical modelling of the non-thermal afterglow emission.
Since the forward-shock afterglow is powered by the kinetic energy transferred to the external medium, it is of particular interest to compare the prompt and afterglow energetics of these events.

The paper is organized as follows.
In Section~\ref{sec:grbs}, we describe all observations available for the two GRBs.
The details of both the MAGIC observations and data analyses are presented in Section~\ref{sec:magic_obs}.
We report the results of the MAGIC data analyses for both GRBs in Section~\ref{sec:results}, and present the modelling of GRB~201015A in Section~\ref{sec:modeling}.
Sections~\ref{subsec:discuss_29A}, \ref{subsec:discuss_15A}, and \ref{subsec:discuss_two} review previous models of GRB~190829A, discuss the modelling results of GRB~201015A, and describe their similarities, respectively.
Our concluding remarks are given in Section~\ref{sec:conclusions}.

\section{VHE GRBs with low isotropic-equivalent prompt gamma-ray energies}
\label{sec:grbs}
We describe the properties of the two GRBs based on all available observations, except the MAGIC observations which are described in Section~\ref{sec:magic_obs}.

\subsection{GRB~190829A}
\label{subsec:29A_obs}
GRB~190829A was detected by the Gamma-ray Burst Monitor (GBM) on board the \textit{Fermi} satellite on August 29th 2019 at 19:55:53 universal time (UT) \citep{29a_gbm_alert}, hereafter $T_{0}$. 
The prompt duration $T_{90}$, estimated as the duration of the time interval during which between 5\% and 95\% of the total photon counts are detected, was measured to be $T_{90}=$\SI{59.39 \pm 0.57}{\second}.
After the \textit{Fermi}-GBM detection, the Burst Alert Telescope (BAT) on board the \textit{Swift} satellite triggered on this burst 51 s later, and observations with the X-Ray Telescope (XRT) began 97.3 s after the BAT trigger \citep{29a_swift}.
The observed X-ray light curve exhibits a temporal slope of $\sim -1$ \citep{Chand2020}.
The \textit{Swift} Ultraviolet/Optical Telescope started observations at $T_0 + 158$ s. 

From the ground, the afterglow was observed in the optical, near-infrared (NIR), and radio bands for several days after the burst.
During the afterglow phase, a Type Ic-BL supernova associated with the burst was also observed (\citealt{29a_lt, 29a_grond, 29a_keck, 29a_gtc_sn, 29a_crao}).
The redshift of the host galaxy was measured to be $z=0.0785 \pm 0.0005$ by the 10.4 m Gran Telescopio Canarias (GTC) telescope \citep{29a_gtc_z}, inferring the isotropic-equivalent prompt gamma-ray energy in 10--1000~keV to be $E_{\rm \gamma,iso}\sim\SI{2e50}{erg}$ \citep{29a_gbm_fluence}.

In the high energy range (0.1 to 1~GeV), the Large Area Telescope (LAT) on board \textit{Fermi} observed the burst with no detection \citep{29a_lat}.
An energy flux upper limit of \SI{1.8e-10}{erg.cm^{-2}.s^{-1}} (95\% confidence level, assuming a photon index of -2.0) was derived from observations in the time interval $T_{0}+$\SI{15}{\kilo\second} to $T_{0}+$\SI{30}{\kilo\second} in which the H.E.S.S. observations were performed.

In the VHE range, H.E.S.S. Collaboration detected the GRB \citep{29A_hess_gcn}.
The VHE component of GRB~190829A exhibits an intrinsic spectrum with a photon index of 2 and a temporal decay proportional to $T^{-1.1}$ between 4 and \SI{56}{\hour} after the burst.
Based on the similar temporal and spectral properties of the X-ray and VHE emissions, \citealt{grb190829a} argued that the two emissions arise from the same synchrotron component without a limit imposed on the maximum electron energy.
However, several papers claimed that the VHE emission can be explained by SSC model \citep{LLZhang2021, Salafia2022}.

\subsection{GRB~201015A}
\label{subsec:15A_obs}
GRB~201015A was detected by \textit{Swift}-BAT on October 15th 2020 at 22:50:13 UT, hereafter $T_{0}$ \citep{15a_bat}.
The prompt duration $T_{90}$ was measured to be $T_{90}=$\SI{9.78 \pm 3.47}{\second} in the $(15-350)$~keV band.
The power law index of the BAT spectrum is $-3.03 \pm 0.68$ and the fluence in the $(15-150)$~keV band is measured to be \SI{2.0(6)e-7}{erg\per\cm\squared} \citep{15A_bat_refined}.
\textit{Fermi}-GBM did not trigger onboard at the time of the burst, but the GBM targeted search identified a sub-threshold transient event \citep{15_gbm}.

The redshift of the host galaxy was measured to be 0.426 by the GTC telescope \citep{15a_gtc}, which was later confirmed by Nordic Optical Telescope (NOT) \citep{15A_not_z}.
The isotropic-equivalent prompt gamma-ray energy is estimated to be $E_{\rm \gamma,iso}=\SI{1.1(2)e50}{erg}$ \citep{15a_eiso}.
An optical counterpart was found by the Burst Simultaneous Three-channel Imager mounted on the NUTTelA-TAO \citep{15a_nuttela-tao}, which was later confirmed by other optical telescopes \citep{15a_azt,15a_mmt}.
The optical brightness observed by the NUTTelA-TAO exhibits a clear peak around \SI{300}{\second} in $g'$, $r'$, and $i'$ bands \citep{15a_nuttela-tao}.
An associated supernova component was found with a rise around \SI{5}{days} after the burst and a maximum between \SI{12}{days} and \SI{20}{days} after $T_{0}$ \citep{15a_sn}.
The supernova feature was also confirmed by the Large Binocular Telescope, reporting spectra consistent with those of a Type Ic-BL supernova \citep{15a_lbt}.

At a position consistent with that of the optical afterglow, the Karl G. Jansky Very Large Array (VLA) detected a bright radio source with a flux density of about \SI{1.3e-4}{Jy} at \SI{6}{\GHz} \SI{1.41}{days} after the burst \citep{15a_vla}.

\textit{Swift}-XRT observations started at $T_0+\SI{3214}{\second}$ and lasted up to approximately 1\,day \citep{15a_xrt, 15a_xrt_refined}.
The observed X-ray flux presents a PL decay with index $\sim1.49$.
Late time X-ray observations by the Chandra X-ray Observatory, starting \SI{8.4}{days} after the burst and continuing until \SI{13.6}{days}, detected the afterglow with a flux about two orders of magnitude higher than the expectation from the extrapolation of the PL decay identified by XRT \citep{15a_chandra}.
This was later confirmed by \textit{Swift}-XRT in the time period between \SI{18}{days} and $\SI{21}{days}$ after the burst, also revealing a flattening in the X-ray lightcurve \citep{15a_xrt_late}.

\section{MAGIC observations and data analyses}
\label{sec:magic_obs}
The MAGIC telescopes consist of two \SI{17}{\m} diameter imaging atmospheric Cherenkov telescopes, located at the Roque de Los Muchachos Observatory, La Palma, Canary Islands.
To quickly start observations of transient objects, the telescopes have a lightweight structure, allowing fast repositioning at a speed of \SI{7}{deg\per\s}.
We describe here the MAGIC observations for the two GRBs and the MAGIC data analysis method used in this paper.

\subsection{MAGIC observations of GRB~190829A}
\label{subsec:29A_magic_obs}
Following the H.E.S.S. detection announced in the Gamma-ray Coordination Network (GCN), we scheduled follow-up observations of GRB~190829A.
The MAGIC telescopes started observing the target on August 31st 2019 at 02:23:48 UT, corresponding to $T_0+\SI{30.45}{\hour}$.
The observation lasted for \SI{3}{\hour}, ending at approximately $T_0+\SI{33.50}{\hour}$.
The zenith angle changed from \SI{60}{\degree} at the start of the observations to \SI{38}{\degree} at the end.

The observations were performed under dark night sky.
Weather conditions during the observation were good.
The atmospheric transmission was measured using a light detection and ranging (LIDAR) facility installed at the MAGIC site \citep{lidar_description}.
The median atmospheric transmission measured at an altitude of 9~km was about 0.9, with 1 being the transmission of a clear sky.

\subsection{MAGIC observations of GRB~201015A}
\label{subsec:15A_magic_obs}
The automatic alert system in MAGIC received an alert from \textit{Swift}-BAT via GCN, with the preliminary localization of GRB~201015A (RA: 23~h 37~m 22~s, Dec.: +53~d 23~m 36~s) on October 15th 2020 at 22:50:32 UT, $T_{0}+$\SI{19}{\second}.
The MAGIC observations started at $T_{0}+$\SI{33}{\second} after a fast repositioning, making GRB~201015A one of the fastest GRB follow-up observations conducted by MAGIC.
The total observation time was about \SI{4}{\hour}.
The zenith angle changed from \SI{24}{\degree} to \SI{48}{\degree}.

The data were taken under dark conditions, and the weather conditions were reported to be good by the observers at the site.
While the LIDAR was not operational that night, we could check the stability of the weather conditions by monitoring the number of visible stars in the star-guider cameras pointing toward the field of view of the MAGIC telescopes.
We found that the weather conditions were stable for most of the time, but the latter half of the observations was affected by occasional passing clouds (\SI{0.45}{\hour} in total).
The affected data were removed from the data set, and the remaining data were used in the analysis.

\subsection{Data analysis}
\label{subsec:analysis}
The data analysis is performed entirely with the standard MAGIC Reconstruction Software, MARS \citep{mars}.
The telescope performance, including the sensitivity, energy threshold, and systematic uncertainties under nominal observing conditions, can be found in \citealt{magic_performance}.
For instance, the integral sensitivity above \SI{105}{\GeV} is approximately 20\% of the Crab Nebula flux for an exposure of \SI{20}{\min}.
The significance is calculated using Equation (17) of \cite{lima}.
In quick offline MARS analyses of GRB~201015A, we found a hint of a gamma-ray signal from the location of the GRB with significance $> 3\sigma$, which was announced in GCN \citep{15a_magic}.

In this work, we used dedicated software configurations optimized for each GRB data analysis.
For the optimization of the event-selection cuts, we simulated gamma-ray events from the GRBs (a PL index of -2 is assumed) by convolving the simulated effective area and an assumed flux normalization for each GRB on top of the background taken from the data.
The flux normalization was adjusted so that the distribution of the squared angular distance ($\theta^2$, the angle between the target position and the reconstructed position of the events) roughly matches between the data and simulation.
The background events are extracted from the background regions of the GRB data.
The optimized cuts that yielded the best sensitivity were then obtained using the simulated gamma-ray data set.
Thus, we used these cut values in order to maximize the sensitivity and search for possible signals.
The corresponding energy threshold of the cuts was estimated from the peak energy of the surviving simulated events.

\section{Results}
\label{sec:results}
We present here the results of the MAGIC data analysis for both GRB~190829A and GRB~201015A.

\subsection{GRB~190829A}
\label{subsec:29A_results}
\begin{figure}
\centering
\includegraphics[width=0.4\textwidth]{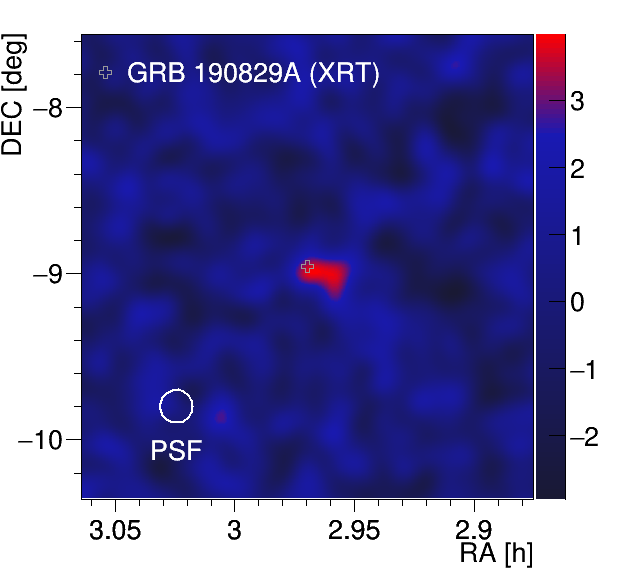}
\caption{Sky map showing the excess significance (in units of standard deviations, pre-trial) measured by MAGIC. The white cross marks the position of GRB~190829A reported by \textit{Swift}-XRT. The point-spread function (PSF) corresponding to 68\% containment is shown as a white circle in the lower-left corner with a radius of 0.071\, deg.}
\label{fig:29a_skymap}
\end{figure}

\begin{figure}
\centering
\includegraphics[width=0.4\textwidth]{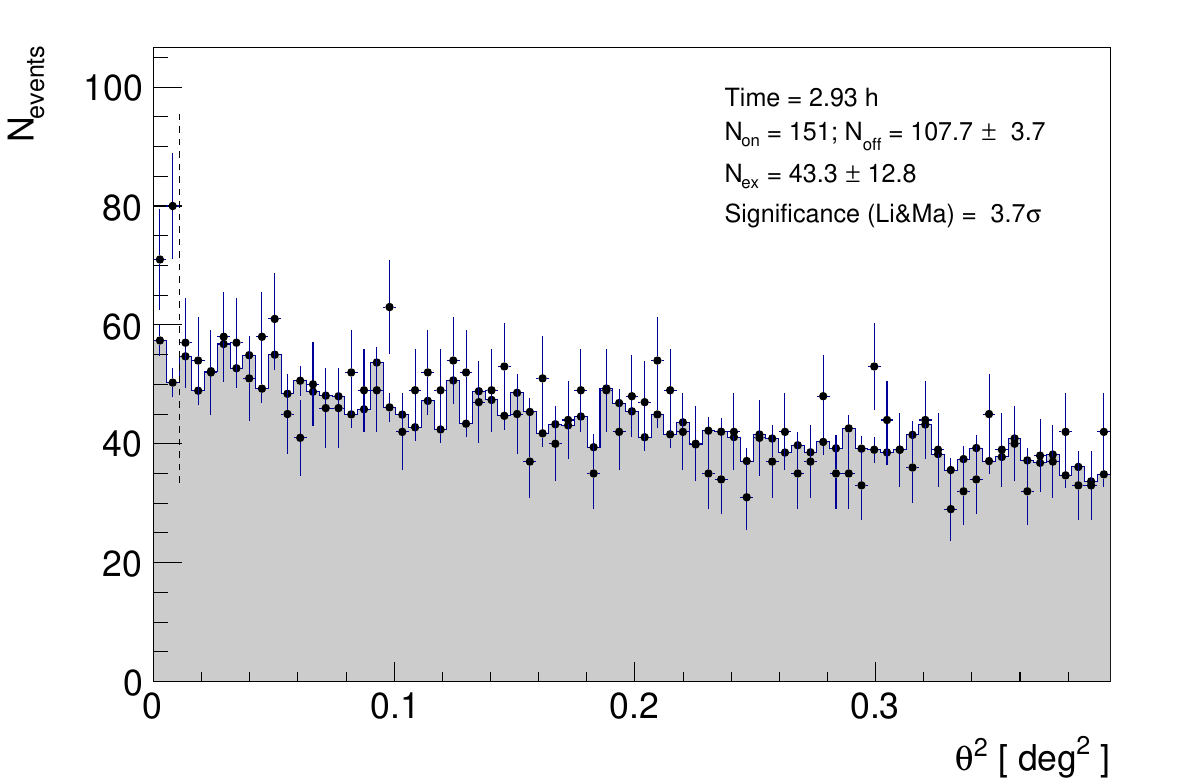}
\caption{Distribution of the squared angular distance, $\theta^2$, between the reconstructed arrival directions of individual events and the nominal source position of GRB~190829A reported by \textit{Swift}-XRT (data points), together with the distribution estimated from background regions (shaded area). Statistical uncertainties on the number of events are shown as vertical error bars. The number of excess events ($43.3 \pm 12.8$) and the significance are evaluated for the range between 0 and the vertical dashed line.}
\label{fig:29a_theta2}
\end{figure}

Fig.~\ref{fig:29a_skymap} shows a sky map of excess significance centered on the GRB~190829A coordinates reported by \textit{Swift}-XRT (RA: 2~h 58~m 10.57~s, Dec.: -8~d 57~m 28.6~s \cite{29a_swift}).
The $\theta^2$ distribution is shown in Fig.~\ref{fig:29a_theta2}.
The Li\&Ma significance of the gamma-ray signal at the GRB position above $\sim200$\,GeV is $3.7\sigma$ (pre-trial).
There are two trials to be considered in the significance as we conducted two analysis cuts (the standard and optimized ones).
The post-trial significance is therefore $3.5\sigma$.

\begin{figure}
\centering
\includegraphics[width=0.4\textwidth]{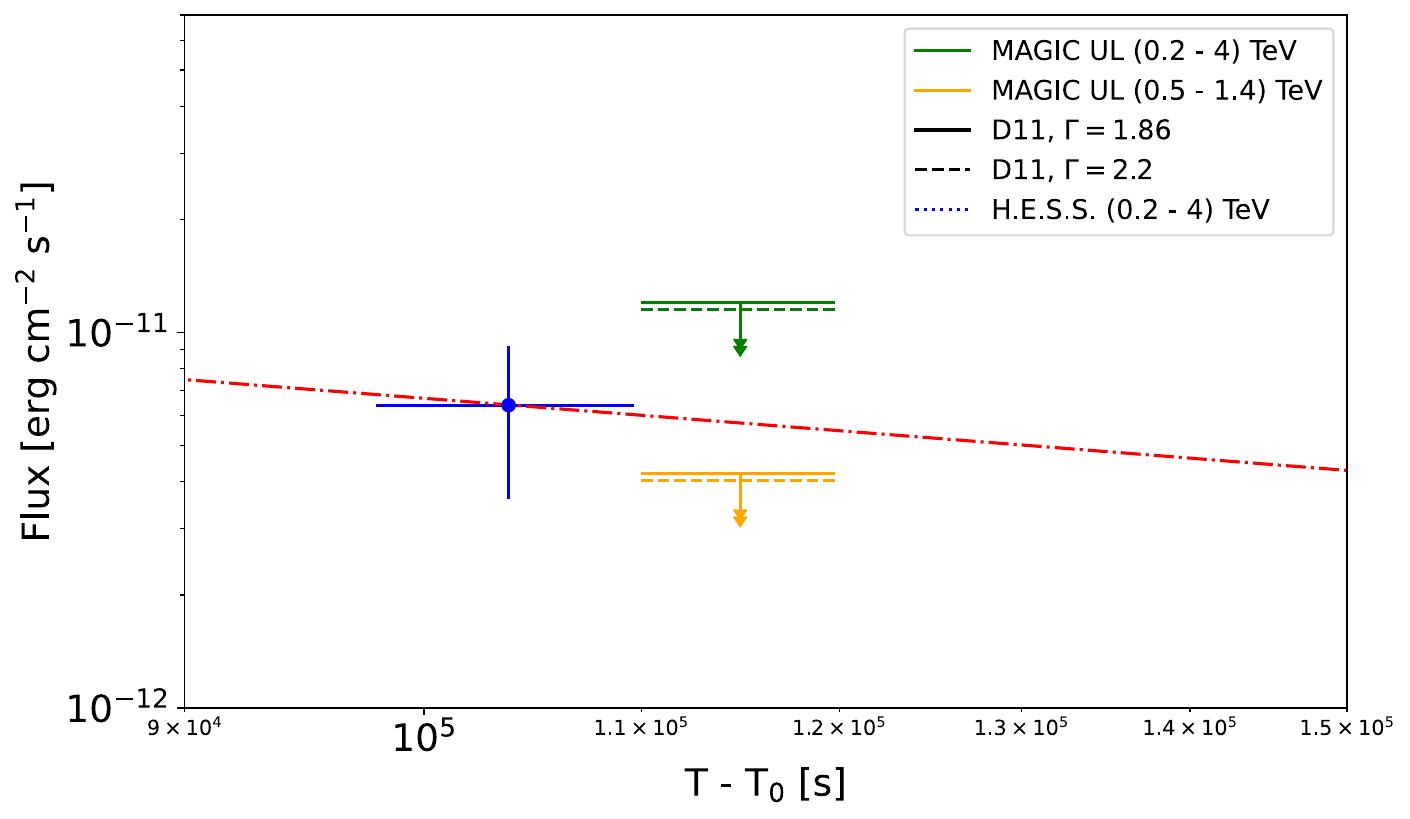}
\caption{The energy light curve of GRB~190829A. The upper limits on the energy flux integrated over the 0.2--4~TeV and 0.5--1.4~TeV energy ranges are shown as green and yellow arrows, respectively. The H.E.S.S. energy flux in the 0.2--4~TeV range is shown in blue, and its power-law curve is shown in red. D11 refers to the EBL absorption model of \citet{Dominguez2011}. Two representative photon indices $\Gamma$ are used for the assumed power-law intrinsic gamma-ray differential photon spectrum.}
\label{fig:29a_lc}
\end{figure}

While no spectral reconstruction can be made due to low photon statistics, we computed a time-integrated energy flux upper limit for GRB~190829A.
We followed the same approach shown in \cite{ul_paper} to estimate the upper limits corrected for extragalactic background light (EBL) absorption (de-absorbed) in two selected energy ranges.
We assumed a power-law function for the intrinsic gamma-ray differential photon spectrum $dN/dE = E^{-\alpha}$, considering two representative photon indices: $\alpha = 1.86$ and $\alpha = 2.2$.
The value $\alpha = 1.86$ corresponds to the best-fit photon index obtained from H.E.S.S. spectral modelling of GRB\,190829A during the observational time window around $\sim 10^5$\,s \citep{grb190829a}, which is comparable to the MAGIC observational window.
We also adopted a steeper index of $\alpha = 2.2$ consistent with results reported for GRB\,190114C \citep{grb190114c_discovery}.
For the EBL absorption we used the model of \cite{Dominguez2011}.
Considering the low redshift of the object and the small differences among EBL models at this distance, no alternative EBL models were considered in the upper-limit calculation.
Then, we computed observed and de-absorbed flux upper limits at the 95\% confidence level using the method of \cite{rolke05} in an energy interval which ensures a total systematic uncertainty below $30\%$.
This results in a low energy edge of $\sim 500$ GeV, representing the threshold for the MAGIC upper limit estimation.
We calculated the MAGIC upper limits for two selected energy ranges, namely [$0.5 - 1.4$] TeV and [$0.2 - 4$] TeV.
In the former interval the upper edge is fixed to 1.5 TeV in the source rest frame.
The latter one is instead chosen to reproduce the same energy interval of the H.E.S.S. observations.
In this case, the de-absorbed upper limit is calculated by extrapolating the MAGIC results in the [$0.5 - 1.4$] TeV energy range to this different energy band but assuming the same intrinsic spectra.
Fig.~\ref{fig:29a_lc} shows the time-integrated MAGIC flux upper-limits in comparison with the H.E.S.S. data point \citep{grb190829a}.
The MAGIC flux upper limit for the [$0.2 - 4$] TeV energy range is compatible with the expectation from the H.E.S.S. light curve.

\subsection{GRB~201015A}
\label{subsec:15A_results}
\begin{figure}
\centering
\includegraphics[width=0.4\textwidth]{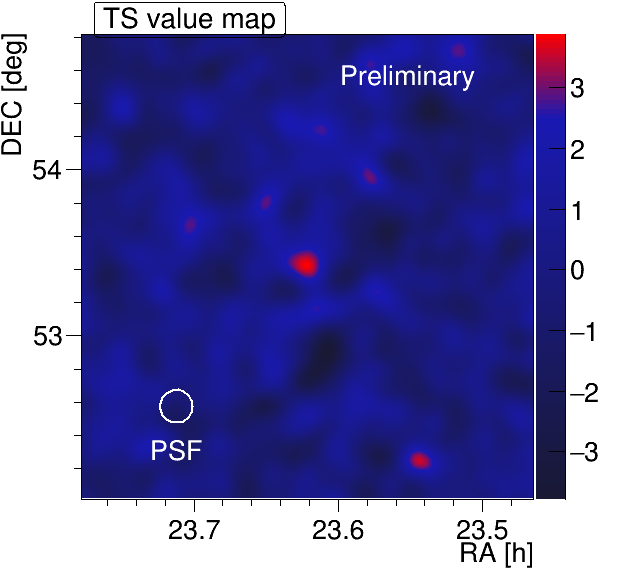}
\caption{Sky map showing the excess significance (in units of standard deviations, pre-trial) measured by MAGIC. The white cross marks the position of GRB~201015A reported by NOT. The PSF corresponding to 68\% containment is shown as a white circle in the lower-left corner with a radius of 0.071\, deg.}
\label{fig:15a_skymap}
\end{figure}

\begin{figure}
\centering
\includegraphics[width=0.4\textwidth]{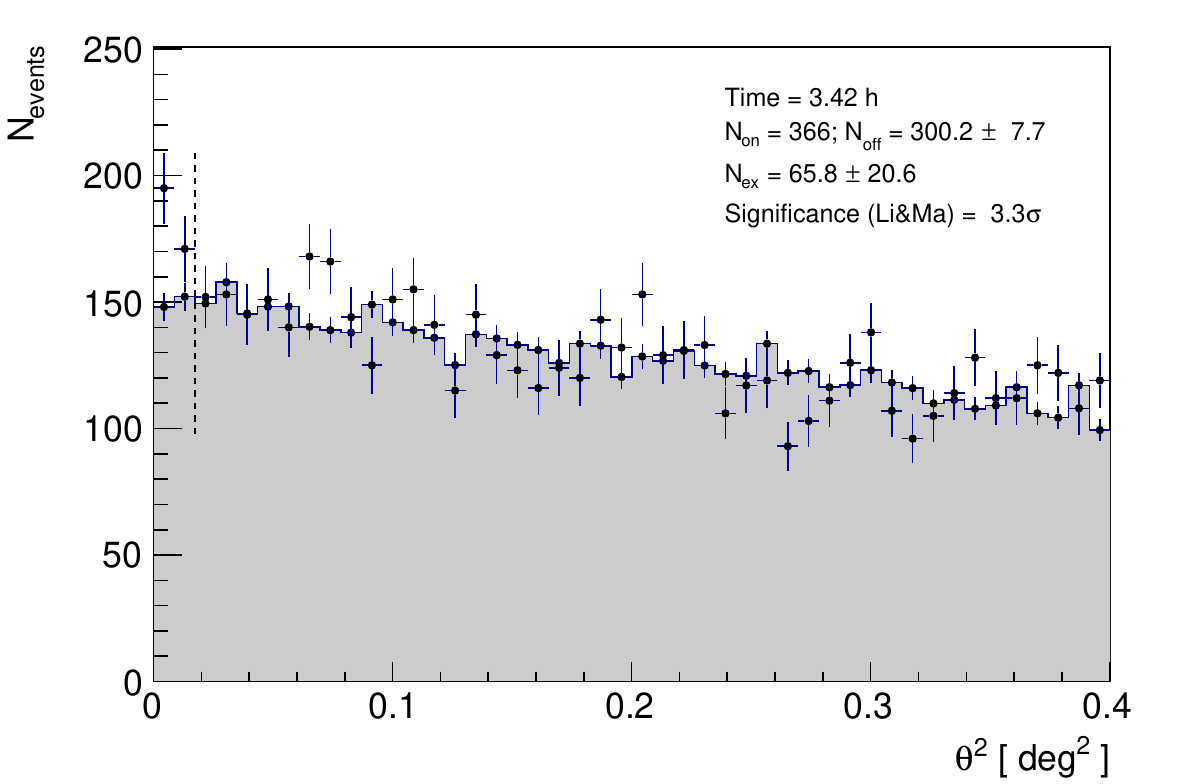}
\caption{Distribution of the squared angular distance, $\theta^2$, between the reconstructed arrival directions of individual events and the nominal source position of GRB~201015A reported by NOT (data points), together with the distribution estimated from background regions (shaded area). Statistical uncertainties on the number of events are shown as vertical error bars. The number of excess events ($65.8 \pm 20.6$) and the significance are evaluated for the range between 0 and the vertical dashed line.}
\label{fig:15a_theta2}
\end{figure}

Fig.~\ref{fig:15a_skymap} shows a sky map of excess significance, centered on the refined GRB coordinates reported by NOT (RA: 23~h 37~m 16.41~s; Dec.: +53~d 24~m 56.5~s \citep{15a_not}).
The $\theta^2$ distribution is shown in Fig.~\ref{fig:15a_theta2}.
The Li\&Ma significance of the gamma-ray signal at the GRB position above $\sim140$\,GeV is $3.3\sigma$ (pre-trial).
Taking a trial factor of 2 into account (the standard and optimized cuts), we obtained a post-trial significance of $3.1\sigma$.

\begin{figure}
\begin{center}
\includegraphics[width=0.95\columnwidth]{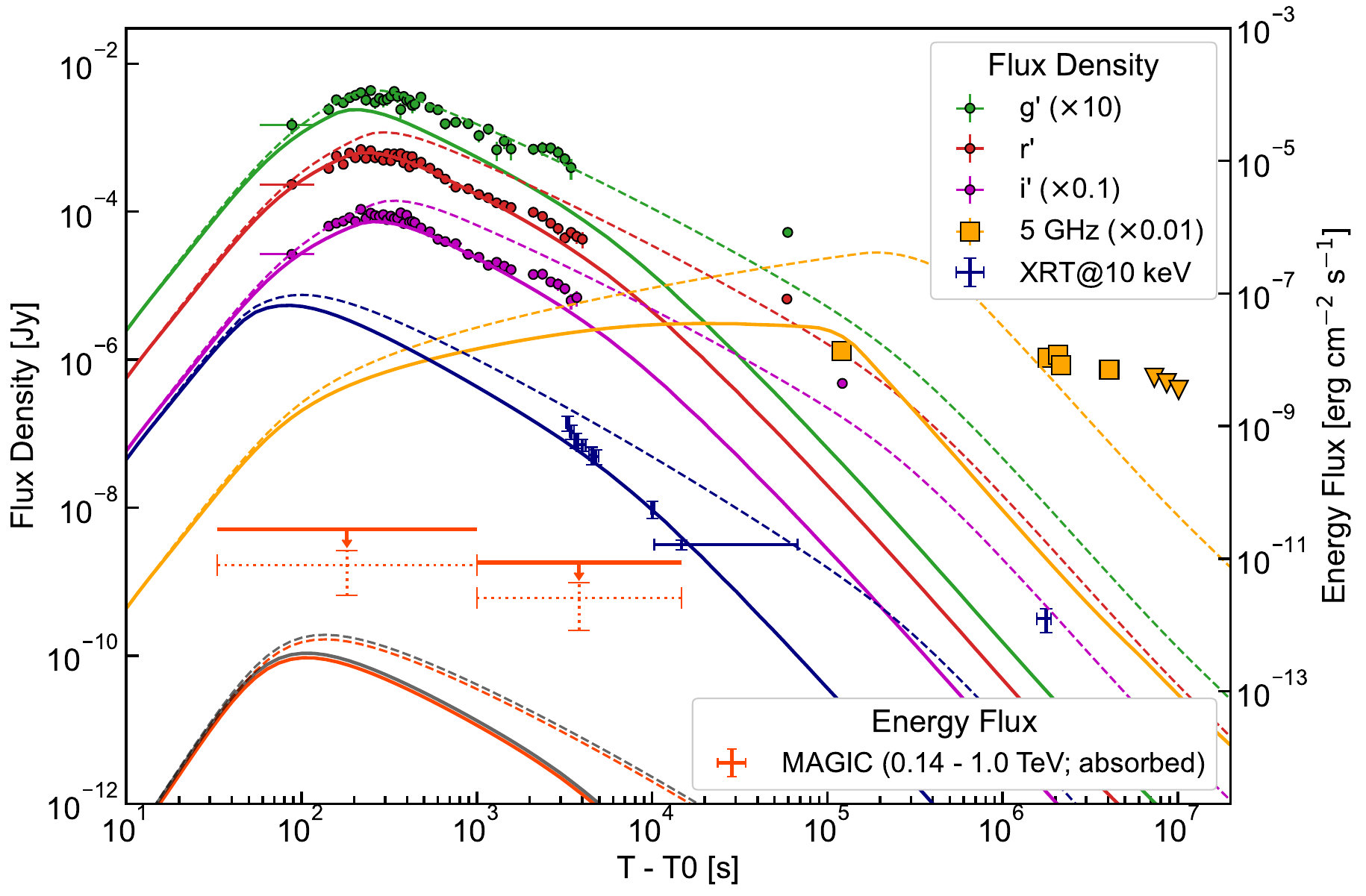}
\caption{Multiwavelength light curves of GRB~201015A compared with
our SSC model (solid lines) with parameters,
$\theta_0=0.02$~rad, $\Gamma_0=150$, $E_{\rm K,iso}=4.0\times10^{52}$~erg, $n_{\rm ISM}=0.4~{\rm cm^{-3}}$, $p=2.5$, $\epsilon_e=0.01$, $\epsilon_B=1.0\times 10^{-3}$, and $f_e=0.3$.
For comparison, the model curves with $\theta_0=0.1$~rad are shown by dashed lines, with all other parameters kept unchanged.
The model predictions in the 0.14--1.0~TeV energy range
are shown with (orange) and without (gray)
EBL attenuation.
The 10 keV flux points of XRT are obtained from the UK \textit{Swift} Science Data Centre.
The optical data (${\it g'}$, ${\it r'}$, and ${\it i'}$ bands) were collected from \citet{Komesh2023, 15a_azt, 15a_mmt}, and the $5$\,GHz radio data from \citet{Giarratana2022}. 
Note that the optical flux densities are not corrected for Galactic and host galaxy extinction, and the MAGIC integral energy fluxes are not corrected for EBL attenuation.
}
\label{fig:15a_lc}
\end{center}
\end{figure}

To estimate the flux, we divided the MAGIC data into two time intervals according to the optical observations whose time coverage overlaps with the MAGIC observations.
The resulting time bins are $T_0+33$--1000~s, $T_0+1000$--14666~s.
The former bin covers a peak found from the optical data, and the latter covers the time after the optical peak.
The flux was estimated by integrating the signal above \SI{0.14}{TeV}, the peak energy of the reconstructed gamma-rays when assuming a power-law spectrum with a photon index of $-2$.
Because of the low significance, as shown in Fig.~\ref{fig:15a_lc}, we calculated 95\% confidence-level flux upper limits using the method described in \citealt{Rolke2001}, obtaining \SI{8.2e-11}{cm^{-2}.s^{-1}} and \SI{2.6e-11}{cm^{-2}.s^{-1}}, respectively. 
On the other hand, despite the limited significance, we can also derive the flux for each time bin, assuming that the excess is a real signal, which gives \SI{2.4+-1.6e-11}{cm^{-2}.s^{-1}} and \SI{7.6+-5.1e-12}{cm^{-2}.s^{-1}}, respectively.

\begin{figure}
\begin{center}
\includegraphics[width=0.95\columnwidth]{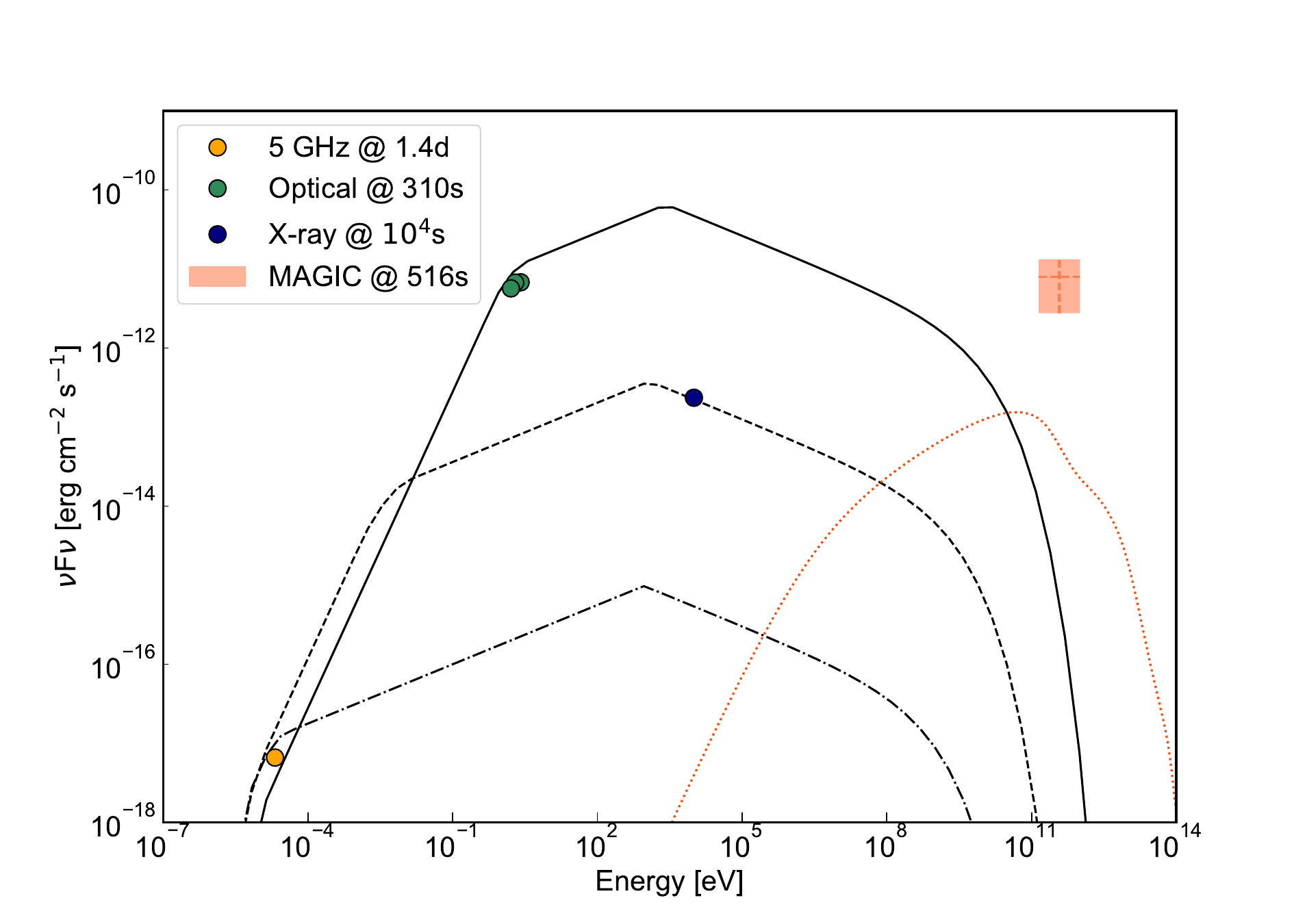}
\caption{Multiwavelength spectral energy distribution of GRB~201015A at various times.
The error box in the VHE gamma-ray range 
indicates only the reconstructed flux for the first time bin, derived from the photon flux by integrating over the 0.14--1.0\,TeV energy range and assuming an intrinsic power-law spectrum with a photon index of -2, including EBL attenuation.
The height of the box corresponds only to statistical errors for the photon flux, and does not account for systematic errors related to the assumed spectral index or EBL model.
}
\label{fig:15a_sed}
\end{center}
\end{figure}

Because of the small number of excess events, an unfolded spectral energy distribution could not be derived. 
Therefore, we estimated the energy flux from the photon flux assuming an intrinsic EBL de-absorbed power-law spectrum with a photon index of -2.
The obtained values of the energy flux for each time bin, integrated over the energy range 
0.14--1.0\,TeV, are \SI{8.0+-5.2e-12}{erg.cm^{-2}.s^{-1}} and \SI{2.6+-1.7e-12}{erg.cm^{-2}.s^{-1}}, respectively, including only the statistical errors.
For the EBL correction, we adapted the model of \citealt{Dominguez2011}.
The error box shown in Fig.~\ref{fig:15a_sed} indicates only the reconstructed flux for the first time bin, derived from the photon flux by integrating over the energy range 0.14--1.0\,TeV.
The height of the box corresponds only to statistical errors for the photon flux, and does not account for systematic errors related to the assumed spectral index and EBL model. 
The standard systematic uncertainty on the flux normalization in the MAGIC telescopes is 15\% \citep{magic_performance}.

We also investigated the potential systematic uncertainty in the energy scale arising from the unknown atmospheric transmission.
We used all cosmic-shower events recorded during the observations after applying event-selection cuts designed to select gamma-like hadron events, and also used the events triggered during the night with clear atmospheric transmission for reference.
We then compared the total event rates in the two data sets over a given range of reconstructed energies.
The systematic uncertainty in the energy scale due to the unknown atmospheric transmission was estimated to be only $\sim 1\%$, indicating that the GRB~201015A data are of good quality.

\section{Multiwavelength modelling of GRB~201015A}
\label{sec:modeling}
In this subsection, we study the multiwavelength afterglow emission from GRB~201015A, assuming an on-axis viewing geometry within the framework of the standard afterglow model \citep[e.g.][]{Sari1998}.
It is considered that a relativistic jet propagates into a uniform interstellar matter (ISM), and the synchrotron and SSC radiation is calculated by using a power-law electron energy distribution.
The parameters of our modelling are
the initial jet opening half-angle $\theta_0$,
the initial Lorentz factor $\Gamma_0$,
the isotropic-equivalent kinetic energy $E_{\rm K,iso}$, 
the constant ISM density $n_{\rm ISM}$,
the electron power-law index $p$, and
the constant microphysics parameters $\epsilon_e$, $\epsilon_B$, and $f_e$, which are the energy fractions of the internal energy going into non-thermal electrons, magnetic fields, and the number fraction of accelerated electrons, respectively.
We first use the analytical expressions given below to constrain these parameters from the X-ray and optical fluxes, the characteristic-frequency conditions, and the jet deceleration time. The resulting multiwavelength emission is calculated with a time-dependent radiation model \citep{Sato2021,Sato2023a}.

The cooling frequency $\nu_c$ and the typical frequency $\nu_m$ can be written as
\begin{eqnarray*}
\nu_c&\simeq&7.4\times10^{14}(1+z)^{-\frac{1}{2}}\epsilon_{B,-1}^{-\frac{3}{2}}E_{K,52}^{-\frac{1}{2}}n_0^{-1}T_h^{-\frac{1}{2}}~~{\rm Hz},\\
\nu_m &\simeq& 2.6 \times 10^{14} (1+z)^{\frac{1}{2}}\chi_p^{2} f_e^{-2} \epsilon_{e,-1}^{2} \epsilon_{B,-1}^{1/2} E_{K,52}^{\frac{1}{2}} T_h^{-\frac{3}{2}}~{\rm Hz},
\end{eqnarray*}
respectively,
where $\epsilon_{e,-1}=\epsilon_e/0.1$, $\epsilon_{B,-1}=\epsilon_B/0.1$, 
$E_{K,52}=E_{\rm K,iso}/10^{52}$,
$n_0=n_{\rm ISM}/1\,{\rm cm^{-3}}$
$\chi_p=\frac{3(p-2)}{p-1}$, 
$T_h=T/1$~hour, 
$T$ is the observer time \citep[see, e.g.,][]{Leventis2012,Gao2013,Zhang2018}.
Here, the factor 3 in the definition of $\chi_p$ is introduced so that $\chi_p$ remains of order unity for typical values of $p\sim2.5$.
Note that the analytic estimates do not include inverse Compton cooling for simplicity.
If the absorption frequency is lower than
$\min\{\nu_m,\nu_c\}$, then it is calculated as
\begin{eqnarray*}
\nu_{a,1}&\simeq& 6.9 \times10^9(1+z)^{-1}\Pi_p f_e^{\frac{8}{5}}\epsilon_{e,-1}^{-1}\epsilon_{B,-1}^{\frac{1}{5}}
E_{K,52}^{\frac{1}{5}}n_0^{\frac{3}{5}}~~{\rm Hz},
\end{eqnarray*}
where
$\Pi_p=0.4\frac{p-1}{p-2}(\frac{(p+2)(p-1)}{3p+2})^{\frac{3}{5}}$,
while 
\begin{eqnarray*}
\nu_{a,2}&\simeq&1.1 \times 10^{13} (1+z)^{\frac{p-6}{2(p+4)}}f_e^{-\frac{2(p-2)}{p+4}} \epsilon_{e,-1}^{\frac{2(p-1)}{p+4}}\nonumber\\
&&\times \epsilon_{B,-1}^{\frac{p+2}{2(p+4)}}E_{K,52}^{\frac{p+2}{2(p+4)}} T_h^{-\frac{3p+2}{2(p+4)}}~{\rm Hz},
\end{eqnarray*}
for $\nu_m<\nu_{a,2}<\nu_c$.
The observed synchrotron radiation flux density $F_\nu(T)$ can be expressed as \citep[e.g.,][]{Sari1998,Gao2013}
\begin{eqnarray*}
F_{1,\nu}(T)&\simeq& 1.1\times10^{16}(1+z)^{\frac{p+2}{4}}\chi_p^{p-1}f_e^{2-p}\epsilon_{e,-1}^{p-1}\nonumber\\
&&\times \epsilon_{B,-1}^{\frac{p-2}{4}}E_{K,52}^{\frac{p+2}{4}}D_{28}^{-2}\nu^{-\frac{p}{2}}T_h^{\frac{2-3p}{4}}~{\rm Jy},
\end{eqnarray*}
for $\nu>\nu_c$, where $D_{28}=d_L/10^{28}~{\rm cm}$ and $d_L$ is the luminosity distance, and
\begin{eqnarray*}
F_{2,\nu}(T)&\simeq&4.6\times10^{12}(1+z)^{\frac{p+3}{4}}\chi_p^{p-1}f_e^{2-p}\epsilon_{e,-1}^{p-1}\\
&&\times \epsilon_{B,-1}^{\frac{p+1}{4}}E_{K,52}^{\frac{p+3}{4}}n_0^{\frac{1}{2}} D_{28}^{-2}\nu^{\frac{1-p}{2}}T_h^{\frac{3(1-p)}{4}}~{\rm Jy},
\end{eqnarray*}
for $\nu_m<\nu<\nu_c$.
Here, we adopt the X-ray, ${\it r'}$-band, and radio frequencies 
as $\nu_X=2.4\times10^{18}$~Hz, $\nu_{r'}=4.8\times10^{14}$~Hz, and $\nu_{R}=5.0\times10^{9}$~Hz, respectively.

In the following, we focus on the early phase when MAGIC observed
this event.
The parameter space is constrained as follows.
From the XRT observation, we obtain the X-ray energy flux density $F_\nu \sim1.4\times 10^{-7}~{\rm Jy}$ at $T=0.9$~hr, the energy flux density in the ${\it r'}$~band $F_\nu \sim1.6\times 10^{-4}~{\rm Jy}$ at $T=0.23$~hr.
We adopt the ${\it r'}$-band as a representative for the optical bands (${\it g'}$, ${\it r'}$, ${\it i'}$).
Since the X-ray and optical observations are not sufficiently simultaneous to uniquely determine the ordering of the characteristic frequencies, we adopt the standard slow-cooling regime with $\nu_m < \nu_{\it r’} < \nu_c < \nu_X$ at $T\sim0.23$~hr and $T\sim0.9$~hr.
The observer time of the flux maximum in the optical band is around $T\sim0.06$~hr.
The optical light curve reaches a maximum, when the jet begins the transition from the free-expansion to the Blandford-McKee phase \citep{Sari1997}, and
the typical frequency $\nu_m$ crosses the optical band \citep{Sari1998}.
If the deceleration time $T_p$ and the crossing time $T_m$ when $\nu_m$ crosses the optical band are not simultaneously,
the light curve has two breaks.
However, the observed optical flux decays monotonically after the peak,
so that the optical peak flux requires $T_p\simeq T_m$.
We assume that the peak in all optical bands is produced by the jet deceleration. 
The crossing time scales with frequency as $T_m \propto \nu^{-2/3}$. 
For the observed optical bands (${\it g'}$, ${\it r'}$, ${\it i'}$), the peak times differ by at most a factor of $\sim0.8$–$1.1$, a small variation.
The conditions of 
$\nu_m\simeq\nu_{\it r'}$ at $T\sim0.06$~hr 
and the deceleration time $T_p\sim0.06$~hr
are needed.
The deceleration time $T_p$ is analytically given by \citep{Sari1997}
\begin{equation}
T_p\simeq 0.025 E_{K,52}^{1/3} n_0^{-1/3} \Gamma_{0,2}^{-8/3}~{\rm hr},
\end{equation}
where $\Gamma_{0,2}=\Gamma_{0}/100$.
The model parameters can be constrained by the following four conditions:
\begin{eqnarray}
&&F_{1,\nu=\nu_X}~(T\simeq0.9~{\rm hr})\simeq1.4\times 10^{-7}~{\rm Jy}\label{eq.F_X},\\
&&F_{2,\nu=\nu_{\it r'}}~(T\simeq0.23~{\rm hr})\simeq1.6\times 10^{-4}~{\rm Jy}\label{eq.F_r}, \\
&&\nu_m~(T\simeq0.06~{\rm hr}) \simeq\nu_{\it r'}\label{eq.cross}, \\
&&T_p \sim 0.06~{\rm hr}\label{eq.peak}.
\end{eqnarray} 
The X-ray photon index is observed to be $\sim2.25$. 
Assuming the slow-cooling regime with $\nu_c < \nu_X$, this implies an electron spectral index of $p \sim 2.5$.
Using Eqs.~(\ref{eq.F_X}), (\ref{eq.F_r}), (\ref{eq.cross}), and (\ref{eq.peak}), with $p=2.5$, we rewrite
four model parameters in terms of $E_{K,52}$ and $n_0$:
\begin{eqnarray}
\epsilon_{e,-1} &\simeq& 75.3\times 10^{-2} E_{K,52}^{-1},\label{eq.epsilon_e}\\
\epsilon_{B,-1}&\simeq& 7.4\times 10^{-2} E_{K,52}^{-1/3} n_0^{-2/3},\label{eq.epsilon_B}\\
f_e&\simeq& 0.19 E_{K,52}^{-5/6}n_0^{-1/6}, \label{eq.f_e}\\
\Gamma_{0,2}&\simeq& 0.74 E_{K,52}^{1/8} n_0^{-1/8}.\label{eq.Gamma_0}
\end{eqnarray}
An allowed region in the $E_{K,52}$--$n_0$ plane is obtained
by
the conditions $\epsilon_B<1/3$, $\epsilon_e<1/3$,  $f_e<1$,
and $\Gamma_0>100$ with Eqs.~(\ref{eq.epsilon_e})--(\ref{eq.Gamma_0}).
At $T\sim1.4$~d, the radio spectral index is $2.3\pm0.1$ by the VLA observation \citep{Giarratana2022}.
When the frequencies $\nu_m$, $\nu_{a}$, and $\nu_R$ satisfy (i)~$\nu_R<\nu_{a,1}<\nu_m$, (ii)~$\nu_R<\nu_m<\nu_{a,2}$, or (iii)~$\nu_m<\nu_R<\nu_{a,2}$, the energy flux density obeys $\nu^2$ or $\nu^{5/2}$ \citep{Giarratana2022}.
However, in both cases (i) and (ii), 
we found no allowed values of 
$E_{K,52}$ and $n_0$.
For the last case (iii),
the relation $\nu_m<\nu_R$ is automatically satisfied, and we get 
a new constraint, $E_{K,52}^{-4/39} n_0^{2/39}>1.0\times 10^{-4}$, 
from $\nu_R<\nu_{a,2}$.

We next perform numerical calculations using a time-dependent radiation model that includes synchrotron and SSC emission, with electron cooling treated self-consistently, including inverse Compton losses with the Klein–Nishina effect taken into account.
The detailed numerical method is described in \citet{Sato2021,Sato2023a}.
Since previous studies report different extinction values for the ${\it g’}$, ${\it r’}$, and ${\it i’}$ bands \citep{Giarratana2022,Ror2023,Komesh2023}, we treated these extinctions as free parameters. 
As a result, we adopted $A_{\it g’}=1.9$~mag, $A_{\it r’}=1.1$~mag, and $A_{\it i’}=0.99$~mag to reproduce the observed optical emission.
As a first step, we adopt a typical initial jet opening half-angle of $\theta_0=0.1$ rad. 
The dashed curves in Fig.~\ref{fig:15a_lc} show the theoretical light curves obtained from numerical calculations for a model with parameters
$\theta_0=0.1$~rad, $\Gamma_0=150$, $E_{\rm K,iso}=4.0\times10^{52}$~erg, $n_{\rm ISM}=0.4~{\rm cm^{-3}}$, $p=2.5$, $\epsilon_e=0.01$, $\epsilon_B=1.0\times10^{-3}$, and $f_e=0.3$,
which satisfies all the requirements for $E_{K,52}$ and $n_0$.
For this model, the predicted radio flux at $T\sim10^5$~s exceeds the observed flux by more than an order of magnitude. 
We therefore examine the effect of reducing only the initial jet opening half-angle.
We do not perform a formal statistical fit to the multiwavelength data. Instead, we adjust only the initial jet opening half-angle, keeping all other model parameters fixed, based on visual inspection of the agreement between the model predictions and the observations.
A smaller opening angle causes the jet break to occur earlier, after which the afterglow emission decays more rapidly. 
Thus, reducing the opening angle can suppress the late-time radio emission \citep{Sato2021,Sato2023b,Sato2025}. 
We therefore adopt $\theta_0=0.02$~rad for the representative model. 
The solid curves in Figs.~\ref{fig:15a_lc} and \ref{fig:15a_sed} show the corresponding theoretical light curves and spectral energy distribution. 
With this smaller opening angle, the model underpredicts the observed flux at late times in the radio, optical, and X-ray bands, as well as the MAGIC upper limits.

\section{Discussions}
\label{sec:discussion}

\subsection{Previous models of GRB~190829A}
\label{subsec:discuss_29A}
Multiwavelength afterglows of GRB~190829A
have attracted considerable attention and have been studied by many authors
\citep{Fraija2021,LLZhang2021,BTZhang2021,Sato2021,Sato2023a,Salafia2022,Sahu2022}
because this event was a nearby GRB with low isotropic-equivalent prompt gamma-ray energy and VHE gamma-ray emission detected by H.E.S.S.
Although the significance of the gamma-ray signal observed by MAGIC is not sufficient for spectral modelling, the derived energy flux level is consistent with an extrapolation of the H.E.S.S. light curve.
Here, we summarize previous models based on multiwavelength data including the H.E.S.S. data.

\citet{Sato2021} 
showed that a single uniform jet model could not
explain the observed multiwavelength afterglow light curves of GRB~190829A.
They studied parameter dependence with the single jet model
\citep{Sato2021}.
In order to avoid overpredicting the observed data,
the early afterglow should be better explained by the
narrow jet (the initial jet opening half-angle $\theta_0=0.015$~rad and the large initial bulk Lorentz factor $\Gamma_0=350$) viewed slightly sideways.
In this model, the observed low prompt gamma-ray energy
is explained by the relativistic beaming effect 
\citep[e.g.][]{Yamazaki2002,Yamazaki2003}.
SSC emission well explains the observed VHE gamma-ray flux 
\citep{Sato2023a}.
GRB~221009A also has a narrow jet component \citep{Sato2023b,LHAASO2023}.
It is interesting to check if the small value of $\theta_0$ may be common for VHE GRBs.
 
Other models assume that the observer's line of sight lies within the jet opening angle (i.e., on-axis viewing) and invoke relatively low initial Lorentz factors \citep{Fraija2021,LLZhang2021,BTZhang2021,Salafia2022,Sahu2022}.
The values inferred in these studies range from $\Gamma_0\simeq11$ to $\sim55$, including $\Gamma_0 \simeq 34$ \citep{Fraija2021}, $\Gamma_0 \simeq 35$ \citep{LLZhang2021}, $\Gamma_0 \approx 25$ \citep{BTZhang2021}, $\Gamma_0 \simeq 55$ \citep{Salafia2022}, and $\Gamma_0 \simeq 11$ \citep{Sahu2022}.
Low initial Lorentz factors may be linked to GRBs with low isotropic-equivalent prompt gamma-ray energies \citep[e.g.][]{Barniol2015,Dereli2022}.
In these models, emission mechanisms for VHE gamma rays are different.
Some studies have suggested the SSC process
\citep{Fraija2021,LLZhang2021,Salafia2022},
while the external inverse-Compton \citep[EIC;][]{BTZhang2021} and photohadronic \citep{Sahu2022} models have been proposed.

\subsection{Modelling discussion of GRB~201015A}
\label{subsec:discuss_15A}

Before $T\sim200$~s, the jet is in the free-expansion phase,
so that the optical light curves follow $F_{\nu}\propto T^{3}$. 
At $T\sim200$~s, the forward shock enters the adiabatic deceleration phase and
subsequently $\nu_m$ crosses the optical bands. 
This explains the nearly achromatic peak observed in the optical light curves, as all optical bands reach their maximum around the jet deceleration time.
After that, $\nu_m$ is lower than the optical bands, so that the optical afterglows follow $F_{\nu}\propto T^{3(1-p)/4}\sim T^{-1.1}$.
The early optical observed light curves are well explained.
The adopted initial opening half-angle is $\theta_0=0.02$~rad, which is very small.
However, our jet satisfies $\theta_0>\Gamma_0^{-1}$.
In a sense, this jet is fat.
The jet break time is estimated as $T_{\rm jet} \sim (3E_{\rm K,iso} /4\pi n_{\rm ISM} m_p c^5)^{1/3}\theta_0^{8/3}$, 
where $m_p$ is the mass of the proton and $c$ is the speed of light \citep{Sari1999}.
For our parameter set, we obtain $T_{\rm jet}\sim10^3$~s.
We note that the observed light curves do not show any clear evidence of a jet break, and therefore do not provide a direct observational constraint on the jet break time.
After the jet break, the X-ray and optical light curves decay rapidly as $F_\nu\propto T^{-p}$ \citep[e.g.][]{Gao2013}, resulting in fluxes lower than the observed late flux in a single jet model.

At 1.4~days, the spectrum follows $F_{\nu}\propto\nu^{5/2}$ for $\nu<\nu_m<\nu_a$ (dashed-dotted line in Fig.~\ref{fig:15a_sed}), and 
then our spectrum index for $\nu<5$~GHz is roughly consistent with the observational result.
Two breaks for $\nu_m$ and $\nu_a$ do not appear in the spectrum,
which is caused by $\nu_m$ crossing $\nu_a$ around 5~GHz band.
\citet{Giarratana2022} showed
the size of the afterglow viewed on-axis is $\leqq5$~pc and $\leqq16$~pc at 25 and 47 days, respectively.
Our modelling parameters are consistent with their estimated size.
The radio flux follows $F_\nu\propto T^{-p}$ after $\nu_m$ crosses the radio band \citep[e.g.][]{Gao2013}, 
so that the late radio flux is inconsistent with the observations in a single jet model.

To explain the late emission, an additional component is required.
\citet{Giarratana2022} reported a supernova component after $T\approx5\times10^4$~s. 
In particular, the peak radio luminosity of a typical type-Ic supernova occurs around $T\sim10^6$~s and is about $10^{26}-10^{28}~{\rm erg~s^{-1}~Hz^{-1}}$ \citep{Bietenholz2021}, broadly consistent with the observed radio luminosity of GRB~201015A of $10^{28}~{\rm erg~s^{-1}~Hz^{-1}}$ at $T\sim10^6$~s. 
The late optical emission may also be partly contributed by the supernova component. 
Note that the late X-ray flux could not be explained by the supernova. 
Another possibility is a two-component jet, in which a wider jet component is introduced in addition to the narrower jet component \citep[e.g.][]{Sato2021,Sato2023a,Sato2023b,Sato2025}. 
In this model, the narrow jet decays steeply at late times, while the wider jet enhances the late emission in X-ray, optical, and radio bands. 
This scenario may explain the observed late flux.

We have adopted a constant ISM density in this work as a minimal model with fewer free parameters.
As an alternative circumburst environment, a wind-like medium can also be considered.
The observed optical emission shows a rapid early-time rise.
In the wind-like medium, producing such a rising optical light curve requires that the jet is still in the free-expansion phase.
However, in this phase, the optical flux is expected to evolve as $F_\nu \propto T^{-(p-1)/2}\sim T^{-0.75}$ (for $\nu_m < \nu < \nu_c$ and adopting $p \simeq 2.5$), which is significantly shallower than the observed optical rise.
Therefore, under the assumptions adopted here, a wind-like medium appears less favored for this event.
This is also consistent with a previous study \citep{Giarratana2022}.

Parameters adopted by \citet{Giarratana2022} are somewhat different from ours.
However, our parameters are within their constraining ranges.
The parameters obtained by \citet{Zhang2023} have very different values from our parameter set.
We constrain the parameter space assuming $p=2.5$.
\citet{Zhang2023} consider $p=2.08$,
which leads to a different region of the allowed parameter space and would explain the apparent inconsistency.
\citet{Patel2023} argue for a relatively large lower limit on the jet opening angle, 
$\theta_{\rm j} \gtrsim 0.3~{\rm rad}$, 
based on models that include sustained energy injection. 
In our analysis, we do not invoke energy injection, 
and therefore a narrower jet opening angle is sufficient to reproduce the observed emission.
Overall, these differences indicate that the inferred parameters are model-dependent and can depend on assumptions about the viewing geometry and circumburst environment.

The evidence for VHE gamma-ray emission is marginal (3.3~sigma, pre-trial), so that
VHE gamma-ray flux may be near the quoted upper limit.
However, our modelling based on the synchrotron emission in the X-ray, optical, and radio bands predicts an SSC flux in the VHE gamma-ray band that is much lower than the observational upper limit.
This is because, within the parameter space constrained to reproduce the X-ray and optical data while not overpredicting the radio emission, the Compton $Y$ parameter obtained from the time-dependent numerical calculation, which accounts for the Klein–Nishina effect, is small, suppressing the SSC emission.
Here, $Y \equiv L_{\rm SSC}/L_{\rm syn}$, where $L_{\rm SSC}$ and $L_{\rm syn}$ are the SSC and synchrotron luminosities, respectively \citep{Sari2001}.
If the putative VHE gamma-ray signal is real, then it may require emission mechanisms other than SSC, such as EIC \citep[e.g.][]{Beloborodov2005,Wang2006,Toma2009,Murase2010,Murase2011,BTZhang2021b,BTZhang2021} and/or hadronic processes \citep[e.g.][]{Bottcher1998,Asano2009,Sahu2020,Sahu2022}.
This point is noteworthy because for all VHE gamma-ray events detected so far, the emissions are consistent with the SSC mechanism.

\subsection{Similarities between GRB~190829A and GRB~201015A}
\label{subsec:discuss_two}

Our modelling suggests a relatively small initial opening half-angle for GRB~201015A, and previous studies have proposed a similarly small angle for GRB~190829A \citep{Sato2021,Sato2023a}.
GRB~221009A has also been reported to have a small opening angle, which is the smallest among VHE GRBs \citep{Sato2023b,LHAASO2023,Ren2024,Zheng2024,Zhang2025,Sato2025}.
These results suggest that narrow jets may be favored in some VHE GRBs, although the inferred opening angles are model-dependent.

GRB~201015A and GRB~190829A have low isotropic-equivalent prompt gamma-ray energies.  
The prompt emission of GRB~190829A consists of two distinct episodes \citep{Chand2020}.
Hereafter, we refer to the first and second emissions as Episode~1 and Episode~2, respectively, following \citet{Chand2020}.
We estimated the prompt efficiency
$\eta_\gamma=E_{\gamma,{\rm iso}}/(E_{K,{\rm iso}}+E_{\gamma,{\rm iso}})$.
Our modelling for GRB~201015A gives $\eta_\gamma\sim2.5\times10^{-3}$.
For Episode~1 of GRB~190829A,
previous models obtained
$\eta_\gamma\sim1.3\times10^{-2}$ in \citet{Fraija2021},
$\eta_\gamma\sim3.1\times10^{-2}$ in \citet{LLZhang2021},
$\eta_\gamma\sim0.4$ for the on-axis viewing case in \citet{Sato2021,Sato2023a},
$\eta_\gamma\sim3.3\times10^{-3}$ in \citet{BTZhang2021}, and
$\eta_\gamma\sim1.3\times10^{-4}$ in \citet{Salafia2022}.
Moreover, these models obtained the efficiency for Episode~2 of GRB~190829A,
$\eta_\gamma\sim7.3\times10^{-2}$ \citep{Fraija2021},
$\eta_\gamma\sim0.16$ \citep{LLZhang2021},
$\eta_\gamma\sim1.9\times10^{-2}$ \citep{BTZhang2021}, and
$\eta_\gamma\sim7.6\times10^{-4}$ \citep{Salafia2022}.
The prompt efficiencies for both GRBs are almost comparable except for \citet{Sato2021,Sato2023a}.
This suggests that, within the on-axis interpretation adopted here and in most of the previous studies, VHE GRBs with low isotropic-equivalent prompt gamma-ray energies may have prompt gamma-ray energies much smaller than their isotropic-equivalent kinetic energies ($E_{{\rm \gamma,iso}} \ll E_{K,{\rm iso}}$).
In contrast, for VHE GRBs with higher isotropic-equivalent prompt gamma-ray energies, afterglow modelling indicates a large isotropic-equivalent kinetic energy in the relativistic outflow, often comparable to or exceeding the isotropic-equivalent prompt gamma-ray energy ($E_{\gamma,{\rm iso}} \lesssim E_{K,{\rm iso}}$) \citep[e.g.][]{Sato2025}.
We note that these previous studies have assumed an on-axis viewing case.
On the other hand, the low observed isotropic-equivalent prompt gamma-ray energies may be explained by off-axis viewing \citep[e.g.][]{Sato2021,Sato2023a}.
In such a scenario, the inferred prompt efficiency can be significantly larger when converted to the on-axis equivalent (e.g., $\eta_\gamma \sim 0.8$ in \citet{Sato2021,Sato2023a}), suggesting that even VHE GRBs with low isotropic-equivalent prompt gamma-ray energies could have intrinsic energetics comparable to those of typical VHE GRBs.
Thus, the low prompt emission efficiency inferred for GRB~201015A should not necessarily be regarded as an intrinsic property of VHE GRBs with low isotropic-equivalent prompt gamma-ray energies, since it depends on the assumed viewing geometry.

Furthermore, the collimation-corrected kinetic energy 
$E_{\rm K, jet}=(\theta_0^2/2)E_{\rm K, iso}$ and
the collimation-corrected prompt gamma-ray energy
$E_{\gamma, {\rm jet}}=(\theta_0^2/2)E_{\gamma,{\rm iso}}$
are estimated.
For our model of GRB~201015A, these values are taken as 
$E_{\rm K, jet}\sim8.0\times10^{48}$~erg and 
$E_{\gamma, {\rm jet}}\sim2.2\times10^{46}$~erg.
Previous works for GRB~190829A obtained
$E_{\rm K, jet}\sim4.5\times10^{49}$~erg, 
$E_{\gamma, {\rm jet}}\sim3.0\times10^{49}$~erg for Episode~1, and
$E_{\gamma, {\rm jet}}\sim1.8\times10^{50}$~erg for Episode~2
for the on-axis viewing case in \cite{Sato2021,Sato2023a},
$E_{\rm K, jet}\sim2.0\times10^{50}$~erg,
$E_{\gamma, {\rm jet}}\sim6.4\times10^{47}$~erg for Episode~1, and
$E_{\gamma, {\rm jet}}\sim3.8\times10^{48}$~erg for Episode~2
in \citet{BTZhang2021}, and
$E_{\rm K, jet}\sim9.0\times10^{51}$~erg,
$E_{\gamma, {\rm jet}}\sim1.2\times10^{48}$~erg for Episode~1, and
$E_{\gamma, {\rm jet}}\sim6.9\times10^{48}$~erg for Episode~2
in \citet{Salafia2022}.
\citet{LLZhang2021} supposed that the ejecta of GRB~190829A may be isotropic.
The collimation-corrected kinetic and gamma-ray energies of GRB~201015A are smaller than those of GRB~190829A.
The small initial jet opening half-angle affects $E_{\rm K, jet}$ and $E_{\gamma, {\rm jet}}$ of GRB~201015A.

The connection between X-ray afterglow emission and high-energy gamma-ray emission has attracted considerable attention in recent years \citep[e.g.][]{Yamazaki2020,Vigliano2026}. 
In particular, previous studies have pointed out that the VHE gamma-ray and X-ray afterglow emission in VHE gamma-ray detected GRBs have comparable energy flux, with $F_{\rm VHE}/F_X\sim0.05$–$0.2$ where $F_{\rm VHE}$ and $F_X$ denote the VHE and X-ray energy flux, respectively \citep{Miceli2022}. 
Here, the VHE fluxes refer to the intrinsic emission, corrected for EBL absorption.
This similarity has motivated theoretical studies exploring possible physical explanations, including self-regulation of the shock through pair production \citep{Derishev2016} and inhomogeneous magnetic fields in the downstream region of the shock \citep{Khangulyan2021,Groselj2024}.
For GRB~201015A, at $T\sim4\times10^3$~s, the VHE gamma-ray energy flux is $\sim2.6\times10^{-12}\,{\rm erg\,cm^{-2}\,s^{-1}}$, corrected for EBL absorption using the model of \citet{Dominguez2011}, while the X-ray flux is $\sim8.5\times10^{-11}\,{\rm erg\,cm^{-2}\,s^{-1}}$, giving $F_{\rm VHE}/F_X\sim0.03$. This ratio is broadly comparable to those found in previously studied VHE GRBs. 
In particular, a similar relative VHE gamma-ray to X-ray emission is found in GRB~190829A \citep{Miceli2022}. 
Thus, our result suggests that the relative VHE to X-ray emission can be comparable to that of other VHE GRBs even for GRBs with low isotropic-equivalent prompt gamma-ray energies, such as GRB~201015A.

\section{Conclusions}
\label{sec:conclusions}
To deepen our understanding of GRBs with low isotropic-equivalent prompt gamma-ray energies, we studied GRB~190829A and GRB~201015A.
GRB~190829A is a long GRB found by \textit{Fermi}-GBM at $z=0.0785$.
The isotropic-equivalent prompt gamma-ray energy of GRB~190829A is 3 orders of magnitude smaller than that of the other VHE GRBs, but it is the nearest VHE GRB so far, which enabled a successful detection by H.E.S.S.
MAGIC observed this GRB on the second night after the burst, following the H.E.S.S. detection.
We performed a dedicated MAGIC data analysis and found a gamma-ray excess above $\sim200$\,GeV with a post-trial significance of $3.5\sigma$ (pre-trial significance is $3.7\sigma$).
Assuming that this excess is real, we derived an upper limit on the energy flux of GRB~190829A in the second night and found it is consistent with the extrapolation of the published light curve by H.E.S.S.
GRB~201015A is a long GRB found by \textit{Swift}-BAT at $z=0.426$.
The isotropic-equivalent prompt gamma-ray energy of GRB~201015A is at the same level as that of GRB~190829A, but the redshift is much larger, making the gamma-ray detection in the VHE regime challenging.
The MAGIC telescopes were able to start observations of this GRB only \SI{14}{\second} after receiving the alert ($T_{0}+$\SI{33}{\second}) thanks to the fast repositioning capability of the MAGIC telescopes, which was crucial for observing this distant GRB with a low isotropic-equivalent prompt gamma-ray energy.
Indeed, GRB~201015A is one of the fastest-followed GRBs observed by MAGIC.
After conducting a dedicated MAGIC data analysis, we obtained a hint of gamma-ray emission from GRB~201015A above $\sim140$\,GeV with a post-trial significance of $3.1\sigma$ (pre-trial significance is $3.3\sigma$).

Assuming that the VHE signal of GRB~201015A is real, we performed multiwavelength modelling on the VHE, X-ray, optical and radio data.
From a one-zone numerical model of synchrotron and SSC radiation, we could successfully reproduce the X-ray, optical and radio fluxes, while significantly underpredicting the putative VHE flux.
This discrepancy cannot be resolved within the SSC framework, hence it might suggest the existence of EIC and/or hadronic processes.
The model suggests a jet opening angle of 0.02~rad for GRB~201015A, similar to those proposed for both GRB~190829A and GRB~221009A.
This may suggest that narrow jets are a common feature of VHE GRBs.
We estimated the prompt efficiency and the collimation-corrected kinetic/prompt gamma-ray energy of GRB~201015A.
The prompt efficiency is estimated to be $\eta_\gamma\sim2.5\times10^{-3}$, which strengthens the argument that GRBs with low isotropic-equivalent prompt gamma-ray energies may have prompt gamma-ray energies much smaller than the kinetic energies inferred from their afterglows.
The collimation-corrected kinetic energy and prompt gamma-ray energy are $E_{\rm K, jet}\sim8.0\times10^{48}$~erg and 
$E_{\gamma, {\rm jet}}\sim2.2\times10^{46}$~erg, respectively, which would make this burst the least energetic VHE GRB reported so far.

The possibility that GRBs with low isotropic-equivalent prompt gamma-ray energies can produce VHE gamma-ray emission at a level that is detectable even at relatively high redshift ($z\sim0.4$) has important implications for both theoretical models and future GRB detection prospects with current facilities and the upcoming Cherenkov Telescope Array Observatory.
Recent studies of GRBs with low isotropic-equivalent prompt gamma-ray energies have demonstrated that such events could indeed be detectable by Cherenkov Telescope Array Observatory under favourable conditions \citep[e.g.][]{Rudolph2022}.

\section*{Author contributions}
List of the main authors in alphabetical order --
D. Miceli: MAGIC data analysis, paper drafting; 
K. Noda: project management and coordination;
Y. Sato: modelling, theoretical interpretation, paper drafting;
Y. Suda: project management, MAGIC data analysis, paper drafting; 
K. Terauchi: MAGIC data analysis, paper drafting; 
R. Yamazaki: theoretical interpretation;
The rest of the authors have contributed in one or several of the following ways: design, construction, maintenance and operation of the instrument(s); preparation and/or evaluation of the observation proposals; data acquisition, processing, calibration and/or reduction; production of analysis tools and/or related Monte Carlo simulations; overall discussions about the contents of the draft, as well as related refinements in the descriptions. 

\begin{acknowledgements}
We would like to thank the Instituto de Astrof\'{\i}sica de Canarias for the excellent working conditions at the Observatorio del Roque de los Muchachos in La Palma. The financial support of the German BMFTR, MPG and HGF; the Italian INFN and INAF; the Swiss National Fund SNF; the grants PID2022-136828NB-C41, PID2022-137810NB-C22, PID2022-138172NB-C41, PID2022-138172NB-C42, PID2022-138172NB-C43, PID2022-139117NB-C41, PID2022-139117NB-C42, PID2022-139117NB-C43, PID2022-139117NB-C44, CNS2023-144504 funded by the Spanish MCIN/AEI/ 10.13039/501100011033 and "ERDF A way of making Europe"; the Indian Department of Atomic Energy; the Japanese ICRR, the University of Tokyo, JSPS, and MEXT; the Bulgarian Ministry of Education and Science, National RI Roadmap Project D01-135/16.07.2025 and the Academy of Finland grant nr. 320045 is gratefully acknowledged. This work has also been supported by Centros de Excelencia ``Severo Ochoa'' y Unidades ``Mar\'{\i}a de Maeztu'' program of the Spanish MCIN/AEI/ 10.13039/501100011033 (CEX2019-000918-M, CEX2021-001131-S, CEX2024-001441-S, CEX2025-001609-S), by AST22\_00001\_9 with funding from NextGenerationEU funds and by the CERCA institution and grants 2021SGR00426, 2021SGR00607 and 2021SGR00773 of the Generalitat de Catalunya; by the Croatian Science Foundation (HrZZ) Project IP-2022-10-4595 and by the University of Rijeka Project uniri-mzi-25-3 funded by the European Union - NextGenerationEU; by the Deutsche Forschungsgemeinschaft (SFB1491) and by the Lamarr-Institute for Machine Learning and Artificial Intelligence; by the Polish Ministry of Science and Higher Education grant No. 2025/WK/04; by the European Union (ERC/MicroStars, 101076533 and INFRA/ACME, 101131928); and by the Brazilian MCTIC, the CNPq Productivity Grant 309053/2022-6 and FAPERJ Grants E-26/200.532/2023 and E-26/211.342/2021.
Y. Suda's work was supported by JSPS KAKENHI Grant Numbers JP21K20368, JP23K13127, JP23H04896, JP25K01028.
The work of Y. Sato was partially supported by JSPS KAKENHI, Grant No.~25KJ0010.
\end{acknowledgements}

\bibliographystyle{aa}
\bibliography{grb29a_15a}

\end{document}